\documentclass[twocolumn,aps,prd,superscriptaddress,nofootinbib]{revtex4-2}
\usepackage{amsmath,amssymb,bm}
\usepackage{graphicx}
\usepackage{dcolumn}
\usepackage{booktabs}
\usepackage{xcolor}
\usepackage{adjustbox}
\usepackage{multirow}
\usepackage{hyperref}

\newif\ifshowcomments
\showcommentsfalse     %

\definecolor{davidgreen}{RGB}{0,135,0}
\definecolor{oleksiipurple}{RGB}{128,0,160}
\definecolor{arvindred}{RGB}{205,0,0}

\ifshowcomments
  \newcommand{\sncomment}[1]{{\textcolor{blue}{\small{\sf{[{\bf Syed Note:} #1]}}}}}
  \newcommand{\hkcomment}[1]{{\textcolor{orange}{\small{\sf{[{\bf Hrishika:} #1]}}}}}
  \newcommand{\dcomment}[1]{{\textcolor{davidgreen}{\small{\sf{[{\bf David:} #1]}}}}}
  \newcommand{\ocomment}[1]{{\textcolor{oleksiipurple}{\small{\sf{[{\bf Oleksii:} #1]}}}}}
  \newcommand{\acomment}[1]{{\textcolor{arvindred}{\small{\sf{[{\bf Arvind:} #1]}}}}}
\else
  \newcommand{\sncomment}[1]{}
  \newcommand{\hkcomment}[1]{}
  \newcommand{\dcomment}[1]{}
  \newcommand{\ocomment}[1]{}
  \newcommand{\acomment}[1]{}
\fi

\newcommand{\tbd}[1]{\textcolor{red}{[#1]}}

\newif\ifmarknew
\marknewfalse
\definecolor{newred}{RGB}{225,85,85}
\definecolor{darkred}{RGB}{139,0,0}

\ifmarknew
  \newcommand{\newtext}[1]{\textcolor{newred}{#1}}
\else
  \newcommand{\newtext}[1]{#1}
\fi

\ifshowcomments
  
\else
  
\fi

\newif\ifmarkprelim
\markprelimfalse   %
\definecolor{prelimblue}{RGB}{0,90,200}
\ifmarkprelim
  
\else
  
\fi

\makeatletter
\newcommand{\popnum}[1]{\@ifundefined{pop@#1}{\tbd{\text{#1?}}}{\@nameuse{pop@#1}}}
\makeatother
\IfFileExists{numbers_population.tex}{\input{numbers_population.tex}}{}

\makeatletter
\newcommand{\senum}[1]{\@ifundefined{se@#1}{\tbd{\text{#1?}}}{\@nameuse{se@#1}}}
\makeatother
\IfFileExists{numbers_single.tex}{\input{numbers_single.tex}}{}

\newcommand{\figplaceholder}[1]{%
  \fbox{\parbox[c][3.2cm][c]{0.92\columnwidth}{\centering\small\sf Figure in preparation\\[2pt] #1}}}

\begin{document}

\title{Dark-Matter-Admixed Neutron Stars in Eccentric Binaries: Fisher Forecasts with 3G and IndIGO-D}

\author{Syed U. Naqvi}
\email[Contact author: ]{syed.naqvi@ifj.edu.pl}
\affiliation{Institute of Nuclear Physics, Polish Academy of Sciences (IFJ PAN), Krak\'ow, Poland}

\author{Hrishika P.}
\affiliation{Dr B R Ambedkar National Institute of Technology, Jalandhar, India}

\author{David Alvarez-Castillo}
\affiliation{Institute of Nuclear Physics, Polish Academy of Sciences (IFJ PAN), Krak\'ow, Poland}
\affiliation{Facultad de Ciencias Físico Matemáticas, U.A.N.L., Av. Universidad S/N, C.U., 66455 San Nicolás de los Garza, N.L., Mexico}

\author{Arvind Kumar}
\affiliation{Dr B R Ambedkar National Institute of Technology, Jalandhar, India}

\author{Oleksii Ivanytskyi}
\affiliation{Institute of Theoretical Physics, University of Wroclaw, Max Born Pl. 9, 50-204, Wroclaw, Poland}
\affiliation{Deutsches Zentrum f\"ur Astrophysik (DZA), Postplatz 1, 02826 G\"orlitz, Germany}

\begin{abstract}
Gravitational-wave (GW) observations of binary neutron stars (BNSs) probe neutron-star structure through the tidal deformability $\Lambda$. A dark-matter (DM) component admixed in neutron stars changes their compactness and tidal response and shifts the $\Lambda(M)$ relation. We forecast how well third-generation (3G) ground-based detectors and the proposed deci-Hz space mission IndIGO-D can detect this shift. We compute $\Lambda(M)$ for baryonic and DM-admixed stars by solving the two-fluid Tolman-Oppenheimer-Volkoff equations for three baryonic equations of state (SLy4, BSk22 and DD2) and DM mass fractions of 5\% and 20\%. We then perform a Fisher analysis with a frequency-domain inspiral model that includes point-particle terms through 3.5PN, tidal terms through 6PN and 3PN eccentric phase corrections, for the Einstein Telescope (ET), Cosmic Explorer (CE) and IndIGO-D, alone and as multiband networks. Treating a small residual eccentricity as a free parameter inflates the tidal uncertainty by a fraction that grows when deci-Hz data are added, from 7.9\% for ET alone to 22.9\% for ET$+$IndIGO-D with seven years of deci-Hz data; this penalty does not depend on the injected eccentricity. Finally, we stack a catalogue of BNS detections to forecast how many are needed to distinguish a DM-admixed from a baryonic population. For a DM fraction of 5\%, a $5\sigma$ separation requires 5--16 detections with ET alone and 2--4 with ET$+$CE$+$IndIGO-D for the three equations of state, a small fraction of one year of 3G observations. These forecasts assume a known baryonic equation of state and are therefore optimistic about attributing a tidal shift to DM.
\end{abstract}

\maketitle

\section{Introduction}
\label{sec:intro}
The binary neutron star (BNS) merger GW170817 opened a direct observational
window onto the internal structure of neutron stars~\cite{LIGOScientific:2017vwq}.
Although the LIGO-Virgo-KAGRA (LVK) cumulative catalog now contains more than two hundred
compact-binary merger candidates~\cite{GWTC4:2025catalog,GWTC4:2025intro}, GW170817
remains the only BNS with an informative tidal measurement; the second confirmed BNS,
GW190425~\cite{LIGOScientific:2020aai}, had a larger total mass
($M_{\rm tot}\sim3.4\,M_\odot$) and lower signal-to-noise ratio, and yielded only weak tidal constraints.
The key quantity measured during the late inspiral is the dimensionless tidal
deformability $\Lambda$. It describes how easily a neutron star is deformed by
the tidal field of its companion: a larger $\Lambda$ corresponds to a more
readily deformed, less compact star~\cite{Flanagan:2007ix,Hinderer:2007mb,
Vines:2011ud,Hinderer:2009ca}. This tidal deformation leaves a small imprint on
the gravitational-wave phase, entering first at the fifth post-Newtonian (5PN)
order~\cite{Flanagan:2007ix,Damour:2009wj}. This single measurement already
delivered the first GW constraints on the dense matter equation of state
(EOS)~\cite{LIGOScientific:2018cki,LIGOScientific:2019eut,Annala:2017llu}, and
third-generation (3G) ground-based observatories such as the Einstein Telescope
(ET)~\cite{Punturo:2010zz,Maggiore:2019gqq,Branchesi:2023mws} and Cosmic Explorer
(CE)~\cite{Reitze:2019iox,Evans:2021gyd} are expected to raise the BNS detection rate by several orders of magnitude.

The current scarcity of tidally informative events is therefore best read not as a
limitation but as a preparatory window, and two considerations make the present
moment a timely one to act on it. First, orbital eccentricity has re-emerged as a concrete concern
for precision inference. Substantial Bayesian evidence for eccentricity has recently been reported for
several binary black holes in GWTC-3, pointing to dynamical formation~\cite{Maurya:2026wly}, and
analysing an eccentric signal with quasi-circular
templates can bias the recovered chirp mass and tidal parameters at the
many-$\sigma$ level, even for the modest residual eccentricities to which 3G detectors, through
their extended low-frequency reach, will for the first time be sensitive~\cite{%
Favata:2013rwa,Saini:2022ecc,DuttaRoy:2024ecc}. Second, dark-matter--admixed neutron
stars (DMANS) have emerged as a well-motivated extension of the baryonic paradigm, in
which a captured dark component shifts the mass--tidal-deformability relation
$\Lambda(M)$ away from its purely baryonic value; yet this shift is strongly
degenerate with the uncertain dense matter EOS, so that even ground-based 3G
detectors may be unable to establish the presence of dark matter (DM) from tidal data
alone~\cite{RafieiKarkevandi:2021goc,Diedrichs:2023trk,Giangrandi:2023hpd,%
Koehn:2024mbz,Kunert:2026unified}. Because both effects are individually subtle and
easily masked in any single event, distinguishing either of them from the
baryonic-EOS signal calls for accurate eccentric-plus-tidal waveforms and a shift
from single-event constraints toward high-precision, population-level statistical
inference---precisely the regime that 3G and deci-Hertz detectors
will open.

\vspace{0.5em}

Of these two systematics, the DM scenario demands the more elaborate
groundwork, since its imprint on the waveform is mediated by the star's internal
structure rather than by the orbital phase alone; we therefore develop it first.
A non-annihilating dark component can be gravitationally bound and thermalized
within the deep potential wells of compact stars over astrophysical timescales
through a range of capture and accumulation mechanisms~\cite{Goldman:1989nd,
Kouvaris:2010jy,Garani:2018kkd,Bramante:2023djs}. Once trapped, a component that
interacts with the nuclear medium essentially only through gravity is naturally
described by a two-fluid Tolman--Oppenheimer--Volkoff (TOV)
framework~\cite{Sandin:2008db,Ciarcelluti:2010ji,Leung:2011zz}. The resulting
stellar structure depends on the underlying microphysics, that is the dark-particle mass
$m_\chi$ and, in a relativistic mean-field description, the relative strengths of
its scalar ($d_s$) and vector ($d_v$) self-interaction
couplings~\cite{Xiang:2014prc,Nelson:2018xtr,Ivanytskyi:2019wxd,Das:2022dmans,Shakeri:2022nicer,%
Grippa:2024svdm}---so that the exotic sector can appreciably reshape the
star's global mass, radius, and tidal response. These are the modifications that
a tidal-deformability measurement of a merging BNS can, in principle, probe~\cite{Nelson:2018xtr,Ellis:2018bkr,Collier:2022cpr,Diedrichs:2023trk,%
RafieiKarkevandi:2021goc,Koehn:2024mbz}.

DM has been included in neutron star models in several ways. In \emph{single-fluid} models the dark particles couple to nucleons, for example through a Higgs portal or through a dark decay channel of the neutron, and the DM enters as an additional contribution to one effective EOS~\cite{Panotopoulos:2017idn,Das:2018frc,Baym:2018ljz,McKeen:2018xwc,Motta:2018rxp}. If the DM interacts with baryons only through gravity, the two components are conserved separately and obey \emph{two-fluid} TOV equations; this has been studied for fermionic DM, free or self-interacting~\cite{Sandin:2008db,Ciarcelluti:2010ji,Leung:2011zz,Ellis:2018bkr,Ivanytskyi:2019wxd,Kain:2021hpk,P:2026pel}, and for \emph{bosonic} DM, which can form a self-interacting condensate~\cite{Henriques:1989ar,RafieiKarkevandi:2021goc,Rutherford:2022xeb,Giangrandi:2023hpd}. In both cases the particle mass and the self-interaction decide whether the DM collects in a core or forms an extended halo~\cite{Nelson:2018xtr,Collier:2022cpr,Diedrichs:2023trk,P:2026pel}. We use the two-fluid description with fermionic DM self-interacting through scalar and vector mediators, as in Ref.~\cite{P:2026pel} (Sec.~\ref{sec:dm_lagrangian}).

\vspace{0.5em}

The observable imprint of the dark sector depends strongly on its spatial distribution inside the star.
A heavy, strongly interacting dark component concentrates into a central ``DM core,'' softening the effective EOS and lowering both the maximum mass and the tidal deformability; a light candidate instead forms an extended ``DM halo'' around the baryonic surface, inflating the apparent radius and shifting the mass--tidal-deformability relation $\Lambda(M)$ away from purely baryonic predictions \cite{RafieiKarkevandi:2021goc,Giangrandi:2023hpd,Diedrichs:2023trk,Collier:2022cpr}. \newtext{For our DM parameters the dark component is expected to form a core (Sec.~\ref{sec:tov}).}
These two settings are structurally distinct, yet full Bayesian parameter-estimation studies show that jointly constraining nuclear empirical parameters (NEPs) and DM properties from ground-based BNS signals remains very difficult \cite{Koehn:2024mbz,Kunert:2026unified}. Because variations in nuclear parameters such as the symmetry-energy slope $L$ or the incompressibility $K_0$ can mimic or mask the structural footprints of a dark sector, the microphysical DM properties are generically only weakly constrained, limited by severe parameter degeneracies.
This motivates a complementary study that targets the degeneracy structure itself rather than a single global fit.

\vspace{0.5em}

In this work we approach the problem through the information budget and the degeneracy geometry of the waveform.
Rather than performing a computationally intensive stochastic search over the full microphysical parameter space, we map the local geometry of the parameter space directly at the waveform level, and we focus on a systematic that is easy to overlook: residual orbital eccentricity $e_0$. Although BNS systems formed through isolated binary evolution are expected to circularize before entering the sensitive band of ground detectors, dynamical formation channels in dense stellar environments or in active-galactic-nucleus disks can leave a subpopulation with measurable residual eccentricity, $e_0\sim 10^{-3}\text{--}10^{-2}$ at a $10\,\mathrm{Hz}$ reference frequency \cite{Samsing:2013kua,Zevin:2018kzq,DuttaRoy:2024ecc}. Hybrid-star evolution offers a further route: an accretion-induced collapse to a third-family compact star can kick the pulsar and leave an eccentric orbit, as proposed for millisecond-pulsar binaries~\cite{Chanlaridis:2024rov,Alvarez-Castillo:2019apz}; we leave such channels for future work.
Because eccentricity decays as $e\propto f^{-19/18}$, a value of $10^{-3}$--$10^{-2}$ at 10\,Hz corresponds to order-unity eccentricity in the deci-Hz band, beyond the reach of the small-eccentricity waveforms used here. We therefore define $e_0$ at $f_{\rm ref}=0.05$\,Hz, where the $\mathcal{O}(e_0^2)$ phase is accurate for $e_0\lesssim10^{-2}$ [equivalently $e(10\,{\rm Hz})\lesssim4\times10^{-5}$], and inject $e_0=10^{-2}$ in the single-event forecasts (Sec.~\ref{sec:waveform}). As we show, the resulting tidal penalty does not depend on the injected $e_0$ within this regime.
Eccentricity enters the phase most strongly at low frequency: at leading order the eccentric correction scales as $e_0^2 (f/f_{\rm ref})^{-19/9}$ relative to the leading circular term \cite{Moore:2016qxz,Moore:2019xkm}, whereas the leading tidal term grows toward high frequency as $f^{10/3}$ relative to the same term. If a residual $e_0$ is neglected in parameter estimation, part of the phasing it would have produced is reabsorbed by the high-PN tidal sector, biasing the inferred $\Lambda$ and potentially mimicking or masking the signature of a DM core \cite{Favata:2013rwa,Favata:2021xmc,Saini:2022ecc,DuttaRoy:2024ecc}.
Quantifying this eccentricity--tidal coupling is therefore essential before any DM interpretation can be trusted.

\vspace{0.5em}

It is tempting to assume that adding low-frequency coverage simply removes the eccentricity problem; our analysis shows the situation is more subtle.
We study the structural synergy of multiband gravitational-wave
astronomy~\cite{Sesana:2016ljz,Isoyama:2018rjb}, combining a 3G ground network
with the recently proposed Indian space-based deci-Hertz mission concept
\mbox{IndIGO-D}~\cite{IndIGOD:2026,Tahelyani:2026dark}, whose fiducial sensitivity targets the
$\sim\!0.1$--$10\,\mathrm{Hz}$ band and which we adopt throughout this work.
IndIGO-D belongs to a broader class of proposed deci-Hertz observatories, such
as DECIGO and B-DECIGO~\cite{Kawamura:2011zz,Isoyama:2018rjb} that bridge the
milli-Hertz and ground-based bands. Its low-frequency reach provides an
exceptionally long lever arm on the early inspiral and dramatically improves the
\emph{absolute} precision on the chirp mass, on $e_0$, and on $\Lambda$ itself.
However---and contrary to the intuition that low-frequency information should
cleanly separate early-inspiral dynamics from late-inspiral tides, we find that
the deci-Hz band is \emph{eccentricity-rich}: it does not decorrelate $\Lambda$
from $e_0$ but instead \emph{increases} their correlation coefficient (from
$|\rho_{\Lambda e_0}|\!\approx\!\senum{BSk22-00-ET-k15-rho}$ for ET alone to $\approx\!\senum{BSk22-00-ETD-k15-rho}$ for
ET$+$IndIGO-D). Relative to an analysis in which $e_0$ is known, marginalizing over eccentricity inflates the tidal error
by the geometric factor
\begin{equation}
\frac{\sigma_\Lambda^{\rm (marg)}}{\sigma_\Lambda^{\rm (fixed\,e_0)}}
= \frac{1}{\sqrt{1-\rho_{\Lambda e_0}^{2}}},
\label{eq:ecc_penalty}
\end{equation}
so the \emph{relative} cost of an unknown eccentricity grows when deci-Hz coverage is added: for a fiducial $1.4+1.4\,M_\odot$ binary the tidal-error inflation is $\approx\senum{BSk22-00-ET-k15-pen}\%$ for ET and $\approx\senum{BSk22-00-ETD-k15-pen}\%$ for ET$+$IndIGO-D, and $\approx\senum{BSk22-00-NET-k15-pen}\%$ once CE is added (Table~\ref{tab:fisher_circular_eccentric_DM}), for seven years of IndIGO-D data. Most of this inflation reflects how much the \emph{circular} analysis gains from the earliest inspiral; the eccentric $\sigma_\Lambda$ hardly depends on the deci-Hz observing time (Sec.~\ref{sec:results_ecc}).

\vspace{0.5em}

To carry out this study over several EOS, DM fractions and detector networks, and over catalogues
of 150--300 events, we adopt the Fisher-information-matrix (FIM) forecasting framework. The Fisher
formalism is the standard tool for such forecasts~\cite{Cutler:1994ys,Vallisneri:2007ev} and has
been used for 3G networks~\cite{Branchesi:2023mws,Evans:2021gyd} and for multiband
observations~\cite{Sesana:2016ljz}, including those with deci-Hz
detectors~\cite{Isoyama:2018rjb,IndIGOD:2026}.
Full Bayesian inference remains the standard for the analysis of individual events, but the FIM
suits the present purpose for three reasons: it gives the local geometry of the
$\Lambda$--$e_0$ correlation, and hence the penalty of Eq.~\eqref{eq:ecc_penalty}, directly and
without sampling noise; it is cheap enough to be evaluated for every event of a catalogue; and at
high signal-to-noise ratio the linear-signal approximation reproduces the width of the
posterior near its peak~\cite{Cutler:1994ys,Vallisneri:2007ev}. The last point holds for the
nearby fiducial binary but less well for distant catalogue events and for parameters that are
poorly measured or close to a physical boundary, such as $e_0$ for ground-based networks alone;
we discuss these limitations in Sec.~\ref{sec:discussion}. The Fisher matrices are inverted after
a diagonal rescaling (Sec.~\ref{sec:fisher}), and the circular limit is treated by removing $e_0$
from the parameter vector: the eccentric phase is quadratic in $e_0$, so its derivative vanishes
at $e_0=0$ and would make the Fisher matrix singular.
As a consistency check, we verify that the penalty obtained from the separate circular and
eccentric Fisher matrices agrees, within the rounding of $\rho_{\Lambda e_0}$, with that from the
correlation coefficient [Eq.~\eqref{eq:ecc_penalty}], and that it does not depend on the
injected $e_0$.

\vspace{0.5em}

Reframing the DM detectability question in terms of information budgeting and detector synergy, this paper assesses whether a DM-admixed BNS population can be distinguished statistically from a purely baryonic one.
Our analysis is organized around three deliverables:
\begin{enumerate}
\item \textbf{Single-event tidal constraints.}
We build two-fluid DM-admixed configurations for three representative baryonic EOS, the soft SLy4, the intermediate BSk22 and the stiff DD2, map the microphysical couplings onto macroscopic tidal shifts $\Delta\Lambda(M)$, and use Fisher forecasts for 3G and deci-Hz networks to quantify the single-event uncertainty $\sigma_\Lambda$ and the associated parameter correlations for each detector network.

\item \textbf{Impact of residual eccentricity.}
Using a frequency-domain PN waveform with tidal phase corrections and 3PN eccentric terms (a \texttt{TaylorF2}-type model), we treat $e_0$ as a free parameter and measure how marginalizing over it widens $\sigma_\Lambda$. We show that this widening follows the geometric factor of Eq.~\eqref{eq:ecc_penalty}, that the $\Lambda$--$e_0$ correlation \emph{strengthens} with the addition of the deci-Hz band, and that the resulting fractional penalty therefore increases---rather than decreases---when the deci-Hz band is added.

\item \textbf{Population stacking and discovery forecasts.}
Because a DM signature in a single typical event may be buried in statistical noise, we combine events into a collective test. Injecting a population against a fixed baryonic baseline, we define the event-level stacking proxy
\begin{equation}
z_i \equiv \frac{\Delta\Lambda(M_i)}{\sigma_{\Lambda,i}},
\qquad
S(N)\equiv\sqrt{\sum_{i=1}^{N} z_i^{2}},
\label{eq:stacking_stat}
\end{equation}
and use $S(N)$ to forecast the number of BNS detections required for $3\sigma$ and $5\sigma$ discrimination between baryonic and DM-admixed populations under different detector configurations and waveform (circular vs.\ eccentric) assumptions.
\end{enumerate}
Together these results quantify how frequency coverage and waveform systematics jointly govern the interpretation of tidal measurements in the presence of exotic matter.

\vspace{0.5em}

The remainder of this paper is organized as follows.
Section~\ref{sec:theory} presents the microphysical DM model and the two-fluid hydrostatic construction of our DMANS configurations and the derivation of the $\Lambda(M)$ sequences. Section~\ref{sec:methodology} describes the frequency-domain PN waveform, the eccentric phase corrections, and the Fisher-matrix infrastructure, including the rescaling and conditioning procedures. Section~\ref{sec:results} presents the single-event error forecasts, the mapping of the eccentricity--tidal degeneracy, and the population-stacking results; Sec.~\ref{sec:discussion} discusses systematics.
We summarize our findings and discuss future prospects in Section~\ref{sec:conclusion}.

\section{Two-Fluid Dark-Matter-Admixed Neutron Stars}
\label{sec:theory}

\subsection{Dark-matter sector}
\label{sec:dm_lagrangian}
The dark sector consists of a Dirac fermion $\chi$ of mass $m_\chi$ that interacts with itself through a scalar field $\phi$ and a vector field $V_\mu$ of masses $m_s$ and $m_v$~\cite{Xiang:2014prc,Das:2022dmans,Grippa:2024svdm,P:2026pel}:
\begin{equation}
\begin{split}
\mathcal L={}&\mathcal L_{\rm B}+\bar\chi\left[i\gamma^\mu\partial_\mu-(m_\chi-g_s\phi)-g_v\gamma^\mu V_\mu\right]\chi\\
&+\tfrac12\left(\partial_\mu\phi\,\partial^\mu\phi-m_s^2\phi^2\right)-\tfrac14V_{\mu\nu}V^{\mu\nu}+\tfrac12m_v^2V_\mu V^\mu ,
\end{split}
\label{eq:dm_lagrangian}
\end{equation}
with $V_{\mu\nu}=\partial_\mu V_\nu-\partial_\nu V_\mu$ and $\mathcal L_{\rm B}$ the baryonic sector (for SLy4, DD2, and BSk22, the corresponding energy-density functional). Scalar exchange is attractive and lowers the effective mass, $m_\chi^*=m_\chi-g_s\bar\phi$; vector exchange is repulsive. No term couples $\chi$, $\phi$ or $V_\mu$ to baryons, so the two components interact only through gravity and their particle numbers are conserved separately, which is what allows the two-fluid treatment below. In the mean-field approximation for cold DM with Fermi momentum $k_F$, density $n_\chi=k_F^3/3\pi^2$ and scalar density $n_s=\pi^{-2}\!\int_0^{k_F}\!k^2m_\chi^*(k^2+m_\chi^{*2})^{-1/2}dk$,
\begin{align}
\epsilon_\chi&=\frac{1}{\pi^2}\int_0^{k_F}\!k^2\sqrt{k^2+m_\chi^{*2}}\,dk+\frac{g_s^2n_s^2}{2m_s^2}+\frac{g_v^2n_\chi^2}{2m_v^2},\\
P_\chi&=\frac{1}{3\pi^2}\int_0^{k_F}\!\frac{k^4\,dk}{\sqrt{k^2+m_\chi^{*2}}}-\frac{g_s^2n_s^2}{2m_s^2}+\frac{g_v^2n_\chi^2}{2m_v^2},
\end{align}
with $g_s\bar\phi=(g_s/m_s)^2n_s$.
The scalar and vector self-interactions are parametrized by the dimensionless couplings
\begin{equation}
d_s=\frac{g_s M_{\rm Pl}}{m_\chi},
\qquad
d_v=\frac{g_v M_{\rm Pl}}{m_\chi},
\end{equation}
where $M_{\rm Pl}$ is the Planck mass; for the parameters of Sec.~\ref{sec:tov} they give $g_s/m_s=0.819~\mathrm{GeV}^{-1}$ and $g_v/m_v=8.19~\mathrm{GeV}^{-1}$. The DM EOS is constructed in the uniform mean-field approximation, with the effective mass $m_\chi^*$ determined self-consistently at each density. For these couplings the scalar term is at most $1\%$ of the vector term, $(g_s/m_s)^2n_s^2\le10^{-2}(g_v/m_v)^2n_\chi^2$, so the DM EOS is set by the vector repulsion.

\subsection{Coupled TOV equations}
\label{sec:tov}
We model DM-admixed neutron stars (DMANSs) as a two-fluid system comprising baryonic matter and a DM component.
The two components interact only gravitationally, and each satisfies hydrostatic equilibrium in the shared spacetime.
The structure is determined by the coupled Tolman--Oppenheimer--Volkoff (TOV) equations (in units $G=c=1$):
\begin{align}
\frac{dP_b}{dr} &= - (\rho_b+P_b)\,
\frac{M_{\rm tot}(r)+4\pi r^3 P_{\rm tot}(r)}{r^2\left(1-\frac{2M_{\rm tot}(r)}{r}\right)},\\
\frac{dP_\chi}{dr} &= - (\rho_\chi+P_\chi)\,
\frac{M_{\rm tot}(r)+4\pi r^3 P_{\rm tot}(r)}{r^2\left(1-\frac{2M_{\rm tot}(r)}{r}\right)},
\end{align}
where $P_{\rm tot}=P_b+P_\chi$ and $\rho_{\rm tot}=\rho_b+\rho_\chi$, with
\begin{equation}
M_{\rm tot}(r)=\int_0^r 4\pi r'^2 \rho_{\rm tot}(r')\,dr'.
\end{equation}

We parameterize the DM admixture by the DM mass fraction $f_{\rm DM}\equiv M_{\rm DM}/M_{\rm tot}$ and the DM microphysical parameters, and compute sequences of stable stellar solutions spanning the relevant parameter ranges.

In this work, the DM component is made of fermionic particles that interact with each other through scalar and vector mediator fields~\cite{Xiang:2014prc,Das:2022dmans,Grippa:2024svdm}. The DM sector is characterized by the fermion mass $m_\chi$, the scalar and vector mediator masses $m_s$ and $m_v$, and the corresponding scalar and vector coupling strengths $d_s$ and $d_v$. We adopt $m_{\chi}=1~\mathrm{GeV}$, $m_s=10^{-23}~\mathrm{GeV}$, $m_v=10^{-15}~\mathrm{GeV}$, $d_s=10^{-4}$, and $d_v=10^{5}$, and DM fractions $f_{\rm DM}\in\{0,\,0.05,\,0.20\}$.
Although such fractions are not reached by DM accretion onto neutron stars~\cite{Kouvaris:2007ay}, the amount of accumulated DM depends on the DM density near the star, so in the central parts of the Galaxy, where this density is high~\cite{Navarro:1995iw}, the DM fraction can reach $\sim10\%$. A significant amount of DM can also be present in the protostellar matter from the beginning of stellar evolution. These routes to substantial DM fractions are discussed in Refs.~\cite{Ivanytskyi:2019wxd,RafieiKarkevandi:2021goc}.

To investigate the dependence of our results on the properties of
nuclear matter, we employ three representative baryonic equations of
state: the soft SLy4~\cite{Douchin:2001sv}, the intermediate BSk22~\cite{Goriely:2013xba,Pearson:2018tkr} and the stiff relativistic mean-field DD2~\cite{Typel:2009sy,Hempel:2009mc}, with maximum masses of $\senum{eos-SLy4-00-mmax}$, $\senum{eos-BSk22-00-mmax}$ and $\senum{eos-DD2-00-mmax}\,M_\odot$ and $\Lambda_{1.4}\approx300$, $630$ and $700$, respectively. For DD2 we use a unified table in which the crust is computed within the same model as the core. All three support the $\sim2\,M_\odot$ pulsars~\cite{Cromartie:2019kug,Fonseca:2021wxt}. SLy4 lies well inside the GW170817 tidal constraint $\Lambda_{1.4}=190^{+390}_{-120}$ (90\%)~\cite{LIGOScientific:2018cki}, baryonic BSk22 just above its upper edge and baryonic DD2 clearly above it, while all DM-admixed configurations at $f_{\rm DM}\ge0.05$ satisfy the bound (DD2 at $f_{\rm DM}=0.05$ only marginally, $\Lambda_{1.4}\approx\senum{eos-DD2-05-lam}$). Including the stiff DD2 lets us test how the detectability scales with the size of $\Lambda$ itself.

DM admixture lowers the maximum mass: for $f_{\rm DM}=0.2$ it falls to $1.62$, $1.79$ and $1.89\,M_\odot$ for SLy4, BSk22 and DD2; all three are in tension with the heaviest observed pulsars. We keep these configurations as illustrative large-fraction cases.
For our DM parameters the dark component is expected to be confined to a core inside the baryonic star ($R_{\rm DM}<R_{\rm B}$); the stellar radius $R$ used throughout is that of the baryonic surface.

\subsection{Tidal deformability $\Lambda(M)$ and DM-induced shifts}
\label{sec:lambda_shift}

The tidal deformability is defined by
\begin{equation}
\Lambda = \frac{2}{3}k_2\left(\frac{R}{M}\right)^5,
\end{equation}
where $k_2$ is the quadrupolar Love number and $R$ the stellar radius.
We compute $\Lambda(M)$ following the standard linear-response formalism \cite{Hinderer:2007mb}.

For each baryonic EOS, we define a baryonic baseline $\Lambda_{\rm B}(M)$ and a DM-admixed relation $\Lambda_{\rm DM}(M;f_{\rm DM},m_\chi,\ldots)$.
The DM-induced shift is
\begin{equation}
\Delta\Lambda(M)\equiv \Lambda_{\rm B}(M)-\Lambda_{\rm DM}(M;f_{\rm DM},m_\chi,\ldots).
\label{eq:deltaLambda_def}
\end{equation}
Both stars in a binary are taken to be DM-admixed with the same $f_{\rm DM}$; for unequal masses the waveform depends on the effective combination
\begin{equation}
\tilde\Lambda=\frac{16}{13}\,\frac{(m_1+12m_2)\,m_1^4\Lambda_1+(m_2+12m_1)\,m_2^4\Lambda_2}{(m_1+m_2)^5},
\end{equation}
which reduces to $\Lambda$ for equal masses.

\paragraph{Data products and interpolation.}
In practice $\Lambda_{\rm B}(M)$ and $\Lambda_{\rm DM}(M)$ are computed on discrete stellar sequences and stored as tables.
We interpolate these tables linearly in $M$ to evaluate $\Lambda(M)$ at the masses of the Fisher injections and catalogue events.

\section{Waveform Model and Fisher Analysis}
\label{sec:methodology}

\subsection{Inspiral waveform}
\label{sec:waveform}

We employ a frequency-domain inspiral model in the stationary-phase approximation,
\begin{equation}
\tilde{h}(f)=\mathcal{A}(f)\,e^{-i\Psi(f)},
\end{equation}
with the phase written as
\begin{equation}
\begin{split}
\Psi(f)={}&2\pi f t_c - \phi_c - \frac{\pi}{4}
+ \Psi_{\rm PP}(f;\mathcal{M}_c,\eta)\\
&+ \Psi_{\rm tidal}(f;\tilde\Lambda)
+ \Psi_{\rm ecc}(f;e_0,f_{\rm ref}),
\end{split}
\end{equation}
where $\Psi_{\rm PP}$ contains point-particle terms through 3.5PN and $\Psi_{\rm tidal}$ includes tidal terms through 6PN~\cite{Flanagan:2007ix,Vines:2011ud}.
When eccentricity is included, $\Psi_{\rm ecc}$ contains the 3PN eccentric phase corrections at leading order in $e_0^2$~\cite{Moore:2016qxz}, with $e_0$ defined at the reference frequency $f_{\rm ref}$.
We use the 3PN, $\mathcal{O}(e_0^2)$ phase of Ref.~\cite{Moore:2016qxz}, including its 2.5PN and 3PN cross terms, with a single reference frequency $f_{\rm ref}=0.05$\,Hz common to all detectors, so that $e_0$ has the same meaning across the network. The eccentricity evolves approximately as $e(f)\simeq e_0(f/f_{\rm ref})^{-19/18}$, so $e_0=10^{-2}$ at $0.05$\,Hz corresponds to $e\approx4\times10^{-5}$ at 10\,Hz. Keeping $e(f)\lesssim0.1$ throughout the band and the neglected $\mathcal{O}(e_0^4)$ phase below 1\,rad requires $e_0\lesssim1.5\times10^{-2}$ at $f_{\rm ref}$, which the single-event injection ($e_0=10^{-2}$) satisfies. The population catalogue extends to $e_0=\popnum{e0hi}$; since $\sigma_\Lambda$ and the penalty do not depend on the injected $e_0$ at this order (Sec.~\ref{sec:param_space}), this affects only $\sigma_{e_0}$. The tidal phase contains the 5PN and 6PN terms in $\tilde\Lambda$; the 6PN term in $\delta\tilde\Lambda$ and the 6.5PN tail~\cite{Valletta:2026tidal} are neglected (Sec.~\ref{sec:discussion}). The single-event forecasts are nonspinning. The population catalogue assigns aligned spins drawn uniformly in $0\le\chi_{1,2}\le0.05$, which enter the point-particle phase through the 1.5PN spin--orbit term but are held fixed in the Fisher analysis.

\subsection{Parameter space}
\label{sec:param_space}

To isolate the tidal sector in a controlled manner, we adopt the parameter vectors
\begin{align}
\bm{\theta}_{\rm circ}&=\{t_c,\phi_c,\ln\mathcal{M}_c,\ln\eta,\tilde\Lambda\},\\
\bm{\theta}_{\rm ecc}&=\{t_c,\phi_c,\ln\mathcal{M}_c,\ln\eta,\tilde\Lambda,e_0\},
\label{eq:param_vector}
\end{align}
for the circular and eccentric analyses, respectively, and compute the corresponding Fisher information matrices. For the single-event forecasts the circular analysis uses a quasi-circular injection and the eccentric analysis injects $e_0=10^{-2}$; the population injections are described in Sec.~\ref{sec:results_population}.

We define the eccentricity penalty as $\sigma_\Lambda^{\rm ecc}/\sigma_\Lambda^{\rm circ}-1$. Because the eccentric phase enters at $\mathcal{O}(e_0^2)$, the $5\times5$ block of the eccentric Fisher matrix equals the circular one up to $\mathcal{O}(e_0^2)$, so this ratio coincides with the marginalized-versus-fixed-$e_0$ ratio of Eq.~\eqref{eq:ecc_penalty}. The $e_0$ row of the Fisher matrix is proportional to $e_0$, so $\rho_{\Lambda e_0}$, and hence the penalty, does not depend on the injected $e_0$: it measures the cost of including eccentricity as a free parameter, not an effect that grows with the true eccentricity. The complementary effect, the bias on $\Lambda$ when a nonzero $e_0$ is ignored, scales as $e_0^2$ and has been studied in Ref.~\cite{DuttaRoy:2024ecc}.

\subsection{Fisher matrix}
\label{sec:fisher}

The Fisher matrix is
\begin{equation}
\Gamma_{ij}=
\left(\frac{\partial\tilde{h}}{\partial\theta_i}\Bigg|\frac{\partial\tilde{h}}{\partial\theta_j}\right),
\end{equation}
with inner product
\begin{equation}
(A|B)=4\Re\int_{f_{\rm low}}^{f_{\rm high}}\frac{\tilde{A}^*(f)\tilde{B}(f)}{S_n(f)}\,df,
\label{eq:inner_product}
\end{equation}
where $S_n(f)$ is the detector noise power spectral density (PSD). For ET we use the 10\,km triangle of Ref.~\cite{Branchesi:2023mws} (low- and high-frequency interferometers combined), for CE the 40\,km detector~\cite{Evans:2021gyd}, and for IndIGO-D the fiducial analytic curve of Ref.~\cite{IndIGOD:2026}; narrow instrumental lines are removed from the ground-based curves. We integrate over $1$\,Hz--$f_{\rm high}$ (ET), $5$\,Hz--$f_{\rm high}$ (CE) and $0.1$--$30$\,Hz (IndIGO-D), with $f_{\rm high}=\min(1\,{\rm kHz},f_{\rm ISCO})$ evaluated with the detector-frame total mass; for our masses this is a flat 1\,kHz. The cutoff is conservative, since tidal information above 1\,kHz is discarded, and lies close to the Roche-contact frequency of a $2.8\,M_\odot$ binary~\cite{Valletta:2026tidal}. Starting IndIGO-D at 0.1\,Hz is an idealization: a $1.4+1.4\,M_\odot$ binary takes $\simeq7$\,yr to evolve from 0.1\,Hz to merger ($\simeq12$\,yr for $1.0+1.0\,M_\odot$), so a 4-yr mission would start at $0.09$--$0.15$\,Hz across our catalogue.

We use the sky- and orientation-averaged amplitude
\begin{equation}
\mathcal{A}(f)=\kappa_d\,\frac{\mathcal{M}_{c,z}^{5/6}}{\sqrt{30}\,\pi^{2/3}D_L}\,f^{-7/6},
\label{eq:amplitude}
\end{equation}
where $\mathcal{M}_{c,z}=(1+z)\mathcal{M}_c$ is the detector-frame chirp mass, $D_L$ the luminosity distance and $\kappa_d$ a geometry factor: $\kappa=1$ for an L-shaped detector with $90^\circ$ arms (CE) and $\kappa_{\rm ET}=3/2$ for the ET triangle, whose three $60^\circ$ interferometers give $3\sin^2 60^\circ=9/4$ times the $\mathrm{SNR}^2$ of a single L-shaped detector with the same noise curve. For IndIGO-D we take $\kappa=1$; halving or doubling the IndIGO-D Fisher matrix changes the single-event ET$+$IndIGO-D penalty by at most $4$ percentage points (from $22.9\%$ to $19.1\%$ and $23.3\%$). The same source at the same distance is used in every detector; single-event forecasts place it at $D_L=40$\,Mpc. For a multiband network the detectors are treated as independent, so that $\Gamma^{\rm net}=\sum_{d}\Gamma^{(d)}$, with common $t_c$ and $\phi_c$.

The covariance matrix is approximated by $\Gamma^{-1}$, and the marginal uncertainty on $\tilde\Lambda$ is
\begin{equation}
\sigma_{\Lambda}=\sqrt{\left(\Gamma^{-1}\right)_{\tilde\Lambda\tilde\Lambda}}.
\label{eq:sigmaLambda_def}
\end{equation}
We invert $\Gamma$ after a diagonal (Jacobi) rescaling, which removes the large dynamic range between parameters (condition numbers up to $\sim10^{4}$); events for which the inversion fails are flagged and excluded.

\section{Results}
\label{sec:results}

We present results in three parts aligned with the aims in Sec.~\ref{sec:intro}.

\begin{figure*}[t]
    \centering
    \IfFileExists{plots/delta_lambda_log.pdf}{\includegraphics[width=0.95\linewidth]{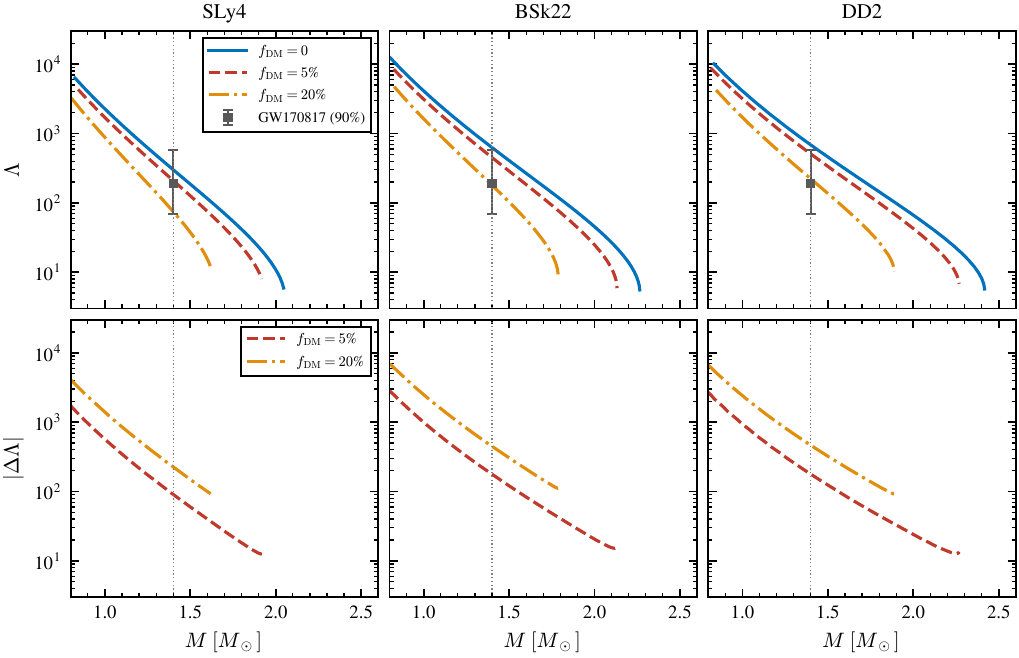}}{\figplaceholder{missing plots/delta\_lambda\_log.pdf}}
    \caption{Tidal deformability $\Lambda$ (upper panels) and the absolute DM-induced shift $|\Delta\Lambda|$ at equal mass (lower panels) as functions of the neutron-star mass $M$, on the stable branches. The columns correspond to the SLy4, BSk22 and DD2 equations of state. Solid blue, dashed red and dash-dotted orange curves represent $f_{\rm DM}=0$, $0.05$ and $0.20$. The grey bar is the GW170817 constraint $\Lambda_{1.4}=190^{+390}_{-120}$ (90\%)~\cite{LIGOScientific:2018cki}; the dotted line marks $1.4\,M_\odot$.}
    \label{fig:lambda_shift}
\end{figure*}

\subsection{DM-induced shifts in $\Lambda(M)$}
\label{sec:results_lambda}

\begin{figure}[t]
  \centering
  \IfFileExists{plots/mass_radius.pdf}{\includegraphics[width=\columnwidth]{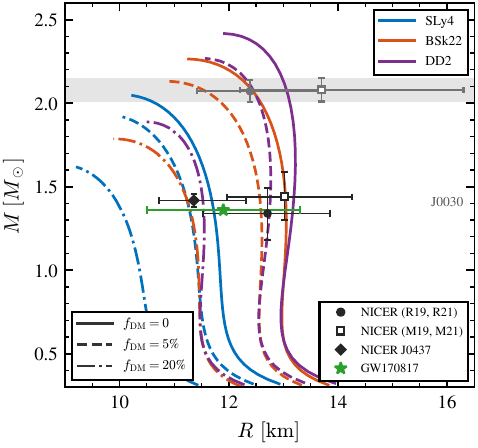}}{\figplaceholder{Mass--radius relations (plots/mass\_radius.pdf)}}
  \caption{Mass--radius relations of baryonic and DM-admixed neutron stars for SLy4 (blue), BSk22 (red-orange) and DD2 (purple), with $f_{\rm DM}=0$ (solid), $5\%$ (dashed) and $20\%$ (dash-dotted); stable branches only, $R$ is the radius of the baryonic surface. The grey band is the mass of PSR J0740+6620, $2.08\pm0.07\,M_\odot$~\cite{Fonseca:2021wxt}. Error bars: NICER mass--radius measurements (68\% credible) of PSR J0030+0451~\cite{Riley:2019yda,Miller:2019cac} and PSR J0740+6620~\cite{Riley:2021pdl,Miller:2021qha} (filled circles: Riley et al.; open squares: Miller et al.) and of PSR J0437$-$4715~\cite{Choudhury:2024xbk} (diamond); green star: GW170817, $R=11.9\pm1.4$\,km (90\%) at $M\simeq1.36\,M_\odot$~\cite{LIGOScientific:2018cki}.}
  \label{fig:mass_radius}
\end{figure}

We first quantify how DM admixture modifies $\Lambda(M)$ relative to baryonic baselines, computing $\Delta\Lambda(M)$ [Eq.~\eqref{eq:deltaLambda_def}] for representative DM fractions (Fig.~\ref{fig:lambda_shift}).
For the baryonic EOS we obtain $\Lambda_{1.4}=\senum{eos-SLy4-00-lam}$, $\senum{eos-BSk22-00-lam}$ and $\senum{eos-DD2-00-lam}$ and $R_{1.4}=\senum{eos-SLy4-00-rad}$, $\senum{eos-BSk22-00-rad}$ and $\senum{eos-DD2-00-rad}$\,km for SLy4, BSk22 and DD2 (Fig.~\ref{fig:mass_radius}). A DM fraction of 5\% lowers $\Lambda_{1.4}$ by $\senum{eos-SLy4-05-dlam}$, $\senum{eos-BSk22-05-dlam}$ and $\senum{eos-DD2-05-dlam}$ ($26$--$30\%$), and 20\% by $\senum{eos-SLy4-20-dlam}$, $\senum{eos-BSk22-20-dlam}$ and $\senum{eos-DD2-20-dlam}$ ($68$--$75\%$); it also lowers the maximum mass to $\senum{eos-SLy4-05-mmax}$, $\senum{eos-BSk22-05-mmax}$ and $\senum{eos-DD2-05-mmax}\,M_\odot$ at $f_{\rm DM}=0.05$. At fixed $f_{\rm DM}$ the fractional shift is thus similar for the three EOS, decreasing slightly with stiffness, and grows with mass: for $f_{\rm DM}=0.05$ from $26$--$27\%$ at $1.2\,M_\odot$ to $28$--$35\%$ at $1.6\,M_\odot$. The \emph{absolute} shift doubles from SLy4 to BSk22, because $\Lambda$ itself does, but is nearly the same for BSk22 and DD2 ($\senum{eos-BSk22-05-dlam}$ and $\senum{eos-DD2-05-dlam}$ at $1.4\,M_\odot$ for $f_{\rm DM}=0.05$), because the smaller fractional shift of DD2 offsets its larger $\Lambda$. The absolute shift $|\Delta\Lambda|$, which is what a GW measurement sees, instead falls steeply with mass because $\Lambda$ itself does (lower panels of Fig.~\ref{fig:lambda_shift}), so light neutron stars carry most of the DM signal in the population analysis of Sec.~\ref{sec:results_population}.
Figure~\ref{fig:mass_radius} compares the sequences with the NICER and GW170817 constraints. All of them except SLy4 at $f_{\rm DM}=0.2$ ($R_{1.4}=10.0$\,km) agree with the GW170817 radius, $11.9\pm1.4$\,km. The 68\% radius interval of PSR J0437$-$4715 ($10.7$--$12.3$\,km) contains SLy4 at $f_{\rm DM}\le0.05$ and BSk22 and DD2 at $f_{\rm DM}=0.2$, while baryonic BSk22 and DD2 ($R_{1.4}=\senum{eos-BSk22-00-rad}$ and $\senum{eos-DD2-00-rad}$\,km) lie above it but within the J0030 intervals. Five of the nine sequences reach the 68\% mass range of PSR J0740+6620: the three baryonic ones and BSk22 and DD2 at $f_{\rm DM}=0.05$. We keep all nine configurations, as benchmarks of how detectable a given tidal shift is.

\subsection{Single-event Fisher forecasts for $\sigma_\Lambda$}
\label{sec:results_single_event}

We compute the statistical uncertainty $\sigma_\Lambda$ for a representative $1.4+1.4\,M_\odot$ BNS across detector networks and frequency bands. For each configuration we compare (i) a purely baryonic injection and (ii) a DM-admixed injection with identical component masses but with $\Lambda=\Lambda_{\rm DM}(M)$ taken from the two-fluid sequences of Sec.~\ref{sec:theory}. The resulting uncertainties are listed in Table~\ref{tab:fisher_circular_eccentric_DM} and the significances in Table~\ref{tab:single_signif}; the full range of component masses enters through the catalogue of Sec.~\ref{sec:results_population}.
For the fiducial $1.4+1.4\,M_\odot$ binary at 40\,Mpc with the BSk22 EOS, ET alone measures $\Lambda$ with $\sigma_\Lambda\approx\senum{BSk22-00-ET-k15-sigecc}$ (eccentric analysis, SNR\,$\approx\senum{BSk22-00-ET-k15-snr}$), compared with a DM-induced shift $\Delta\tilde\Lambda\approx\senum{BSk22-20-ET-k15-dlam}$ at $f_{\rm DM}=0.2$, i.e.\ a significance $\Delta\tilde\Lambda/\sigma_\Lambda\approx\senum{BSk22-20-ET-k15-signifecc}$ for a single nearby event; the full network reaches $\sigma_\Lambda\approx\senum{BSk22-00-NET-k15-sigecc}$.
Because the tidal phase is linear in $\Lambda$, $\sigma_\Lambda$ is almost independent of the EOS: for ET it varies by less than $1\%$ across the nine EOS and $f_{\rm DM}$ combinations, although $\tilde\Lambda$ ranges from $76$ to $698$. The EOS enters only through $\Delta\tilde\Lambda$ (Table~\ref{tab:single_signif}): at $f_{\rm DM}=0.05$ ET alone gives $\senum{SLy4-05-ET-k15-signifecc}\sigma$ (SLy4), $\senum{BSk22-05-ET-k15-signifecc}\sigma$ (BSk22) and $\senum{DD2-05-ET-k15-signifecc}\sigma$ (DD2).
This significance assumes the baryonic EOS is known exactly (Sec.~\ref{sec:discussion}), and it scales as $1/D_L$: typical 3G detections at several hundred Mpc are individually far less informative, which motivates the population analysis of Sec.~\ref{sec:results_population}.

\IfFileExists{table_single_signif.tex}{% generated by SingleEvent_figures.ipynb
\begin{table}[t]\centering\small
\setlength{\tabcolsep}{3pt}
\begin{adjustbox}{max width=\columnwidth}
\begin{tabular}{llccccc}
\hline\hline
EOS & $f_{\rm DM}$ & $\tilde\Lambda$ & $\Delta\tilde\Lambda$ & ET & ET$+$IndIGO-D & ET$+$CE$+$IndIGO-D \\
\hline
SLy4 & 0 & 301 & -- & [7.8] & [6.2] & [4.2] \\
 & 0.05 & 212 & 90 & 12 & 14 & 22 \\
 & 0.2 & 76 & 225 & 29 & 36 & 54 \\
\hline
BSk22 & 0 & 634 & -- & [7.8] & [6.2] & [4.2] \\
 & 0.05 & 455 & 179 & 23 & 29 & 43 \\
 & 0.2 & 180 & 454 & 58 & 73 & 109 \\
\hline
DD2 & 0 & 698 & -- & [7.8] & [6.2] & [4.2] \\
 & 0.05 & 515 & 183 & 23 & 30 & 44 \\
 & 0.2 & 225 & 474 & 61 & 77 & 114 \\
\hline
\hline
\end{tabular}
\end{adjustbox}
\caption{Single-event significance $\Delta\tilde\Lambda/\sigma_\Lambda^{\rm ecc}$ of the DM-induced tidal shift for a $1.4+1.4\,M_\odot$ BNS at 40\,Mpc ($\kappa_{\rm ET}=3/2$, eccentric 6-parameter Fisher). Square brackets: $\sigma_\Lambda^{\rm ecc}$ of the baryonic injection. The significance assumes the baryonic EOS is known exactly and scales as $1/D_L$.}
\label{tab:single_signif}
\end{table}
}{\tbd{missing table\_single\_signif.tex}}

\subsection{Impact of residual eccentricity}
\label{sec:results_ecc}

We quantify how marginalizing over residual eccentricity modifies $\sigma_\Lambda$ and thus the detectability of a DM-induced shift $\Delta\Lambda$.
Table~\ref{tab:fisher_circular_eccentric_DM} compares circular (5-parameter) and eccentric (6-parameter) analyses of a $1.4+1.4\,M_\odot$ binary.
Adding detectors tightens $\Lambda$, while the fractional penalty $\sigma_\Lambda^{\rm ecc}/\sigma_\Lambda^{\rm circ}-1$ is largest when the deci-Hz band is included: $\approx\senum{BSk22-00-ET-k15-pen}\%$ for ET, $\approx\senum{BSk22-00-CE-k15-pen}\%$ for CE, $\approx\senum{BSk22-00-ETD-k15-pen}\%$ for ET+IndIGO-D and $\approx\senum{BSk22-00-NET-k15-pen}\%$ for ET+CE+IndIGO-D, with nearly identical values for $f_{\rm DM}=0$ and $0.2$. As shown in Sec.~\ref{sec:param_space}, these values do not depend on the injected $e_0$: at this order the phase is linear in $e_0^2$, so the $e_0$ column of the Fisher matrix scales with $e_0$ and the correlation coefficients do not.

\begin{figure}[t]
  \centering
  \IfFileExists{plots/lambda_e0_ellipse.pdf}{\includegraphics[width=\columnwidth]{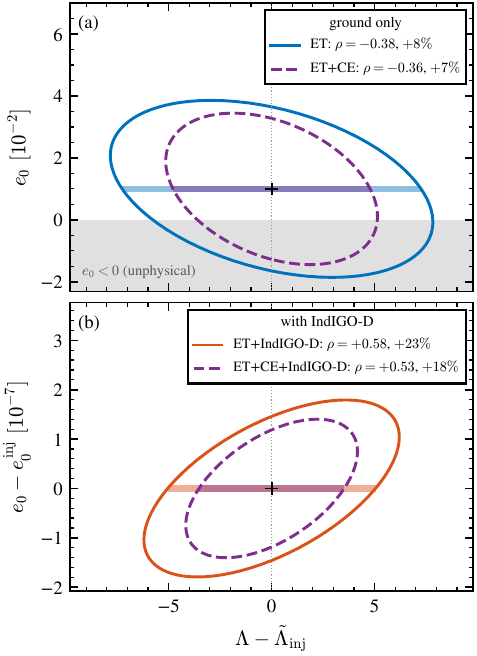}}{\figplaceholder{missing plots/lambda\_e0\_ellipse.pdf}}
  \caption{Fisher $1\sigma$ ellipses ($\Delta\chi^2=1$) in the $\Lambda$--$e_0$ plane for the fiducial
  $1.4+1.4\,M_\odot$ BNS at 40\,Mpc (BSk22, $f_{\rm DM}=0$, $\kappa_{\rm ET}=3/2$, $e_0=10^{-2}$ at
  $f_{\rm ref}=0.05$\,Hz), marginalized over $t_c$, $\phi_c$, $\mathcal M_c$ and $\eta$.
  (a) Ground-based networks: $e_0$ is not resolved and the ellipse extends into the unphysical region
  $e_0<0$ (grey), so these penalties are upper estimates. (b) With IndIGO-D (note the $e_0$ scale, $10^{-7}$ instead of $10^{-2}$): $e_0$ is resolved to
  $\sim10^{-7}$, but $\rho_{\Lambda e_0}$ changes sign and grows. Thick bars: circular (5-parameter)
  $\pm\sigma_\Lambda$, equal to the width of the ellipse at the injected $e_0$; the eccentric
  $\sigma_\Lambda$ is the half-width of its projection, and the ratio of the two is $1/\sqrt{1-\rho_{\Lambda e_0}^2}$.
  The legend gives $\rho_{\Lambda e_0}$ and the penalty for each network.}
  \label{fig:lambda_e0_ellipse}
\end{figure}

The origin of the penalty is visible in Fig.~\ref{fig:lambda_e0_ellipse}, which shows the $1\sigma$ ellipses in the $\Lambda$--$e_0$ plane after marginalizing over $t_c$, $\phi_c$, $\mathcal M_c$ and $\eta$. The circular $\sigma_\Lambda$ is the width of the ellipse at the injected $e_0$, the eccentric $\sigma_\Lambda$ is the half-width of its projection onto the $\Lambda$ axis, and their ratio is $1/\sqrt{1-\rho_{\Lambda e_0}^2}$ [Eq.~\eqref{eq:ecc_penalty}]. For ET and ET$+$CE the eccentricity is not resolved ($\sigma_{e_0}\approx2.4$--$2.9\,e_0$) and the correlation is moderate and negative, $\rho_{\Lambda e_0}\approx-0.37$; the ellipse extends into the unphysical region $e_0<0$, which is why the ground-only penalties are upper estimates. Adding IndIGO-D determines $e_0$ to $\sigma_{e_0}\approx(1.4$--$1.8)\times10^{-7}$, a relative precision of $\sim10^{-5}$, but it also reverses the sign of the correlation and strengthens it to $\rho_{\Lambda e_0}\approx+0.53$--$0.58$. A better measurement of $e_0$ therefore does not reduce the penalty: what matters for $\Lambda$ is how strongly the two parameters are correlated, not how precisely $e_0$ itself is determined.

\begin{figure*}[t]
  \centering
  \IfFileExists{plots/single_tobs.pdf}{\includegraphics[width=0.9\textwidth]{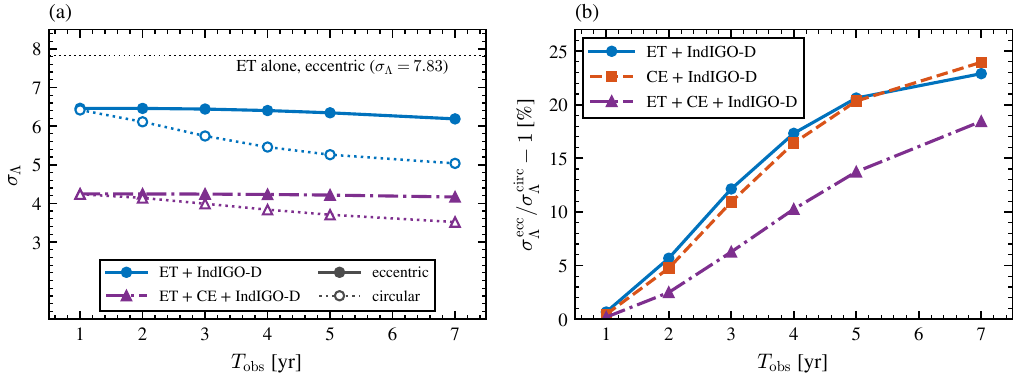}}{\figplaceholder{$\sigma_\Lambda$ and penalty vs IndIGO-D observing time (plots/single\_tobs.pdf)}}
  \caption{Dependence on the IndIGO-D observing time $T_{\rm obs}$ for a $1.4+1.4\,M_\odot$ BNS at 40\,Mpc (BSk22, $f_{\rm DM}=0$, $\kappa_{\rm ET}=3/2$, $e_0=10^{-2}$ at 0.05\,Hz). (a) $\sigma_\Lambda$ for the circular (dashed, open markers) and eccentric (solid) analyses; the dotted line is ET alone (eccentric). (b) Eccentricity penalty $\sigma_\Lambda^{\rm ecc}/\sigma_\Lambda^{\rm circ}-1$. The deci-Hz band starts at $f_{\rm low}=0.099$, $0.122$ and $0.206$\,Hz for $T_{\rm obs}=7$, $4$ and $1$\,yr.}
  \label{fig:single_tobs}
\end{figure*}

The growth of the penalty with deci-Hz coverage does not mean that eccentricity degrades the multiband measurement. Figure~\ref{fig:single_tobs} and Table~\ref{tab:single_tobs} vary the IndIGO-D observing time $T_{\rm obs}$, which sets where the deci-Hz band starts. The eccentric $\sigma_\Lambda$ is almost independent of $T_{\rm obs}$ ($6.19$--$6.46$ for ET$+$IndIGO-D and $4.16$--$4.24$ for the full network between seven years and one year), whereas the circular $\sigma_\Lambda$ keeps improving as earlier inspiral is added. The early inspiral fixes the chirp mass, and through the chirp-mass--tidal correlation [$\rho(\mathcal M_c,\Lambda)\approx-0.65$] it also tightens $\Lambda$; when $e_0$ is free, the same information is spent on measuring $e_0$ [$\rho(\mathcal M_c,e_0)\approx-0.91$]. The penalty therefore grows with $T_{\rm obs}$, from below $1\%$ for one year to $\approx23\%$ for seven, while the eccentric multiband result, which is what an analysis that marginalizes over $e_0$ obtains, stays $17$--$21\%$ better than ET alone. The robust multiband figure of merit is the eccentric $\sigma_\Lambda$; the penalty must be quoted together with the assumed $T_{\rm obs}$.

Conversely, a circular template applied to an eccentric signal biases $\Lambda$. In the linear-signal approximation~\cite{Cutler:2007mi} the bias equals $\sigma_\Lambda$ at $e(10\,{\rm Hz})\approx\senum{BSk22-00-ET-k15-ezstar}$ for ET and $\senum{BSk22-00-CE-k15-ezstar}$ for CE (leading-order scaling $e\propto f^{-19/18}$), so for ground-based data alone residual eccentricities below this level can be ignored; our injected $e_0=10^{-2}$ at 0.05\,Hz ($e(10\,{\rm Hz})\approx3.7\times10^{-5}$) gives a bias of only $0.07\,\sigma_\Lambda$ for ET. With IndIGO-D the threshold drops to $e(10\,{\rm Hz})\approx\senum{BSk22-00-ETD-k15-ezstar}$, so any analysis that includes deci-Hz data must model the eccentricity.

\begin{figure*}[t]
  \centering
  \IfFileExists{plots/sigmalambda_penality_3EOS.pdf}{\includegraphics[width=0.8\textwidth]{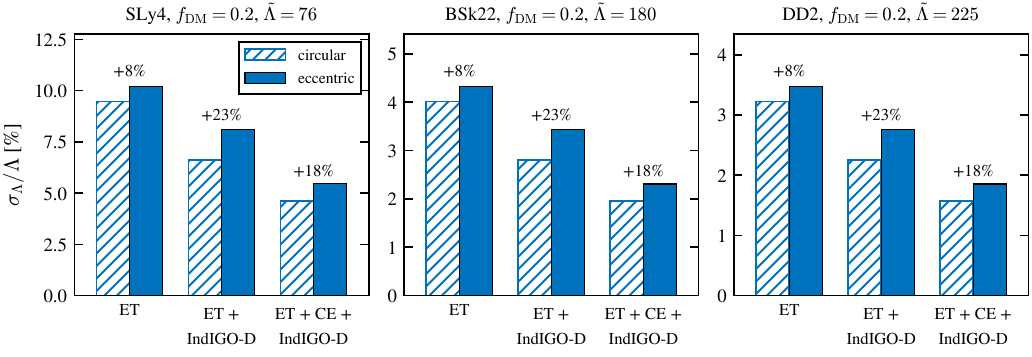}}{\figplaceholder{missing plots/sigmalambda\_penality\_3EOS.pdf}}
  \caption{Single-event Fisher forecast of the fractional tidal
  uncertainty $\sigma_\Lambda/\Lambda$ for a fiducial $1.4+1.4\,M_\odot$
  dark-matter-admixed binary, comparing the circular (5-parameter) and
  eccentric (6-parameter, $e_0=10^{-2}$ at $f_{\rm ref}=0.05$\,Hz) analyses across three detector
  networks and three equations of state (SLy4, BSk22 and DD2) at $f_{\rm DM}=0.2$. Percentages
  denote the eccentricity penalty $\sigma_\Lambda^{\rm ecc}/\sigma_\Lambda^{\rm circ}-1$.
  Adding detectors tightens $\Lambda$ (bar heights fall), while the cost of
  marginalizing over eccentricity is largest once the deci-Hz band is included
  (labels: $\approx\senum{BSk22-00-ET-k15-pen}\%$, $\senum{BSk22-00-ETD-k15-pen}\%$ and $\senum{BSk22-00-NET-k15-pen}\%$ for BSk22).
  The penalty is essentially EOS-independent, showing that it originates in
  the $\Lambda$--$e_0$ measurement degeneracy of the network rather than in the
  nuclear physics.
}
  \label{fig:ecc_penalty_single}
\end{figure*}

Figure~\ref{fig:ecc_penalty_single} shows that the penalty is also essentially independent of the baryonic EOS, so it is a property of the network's $\Lambda$--$e_0$ degeneracy rather than of the nuclear physics.

\subsection{Population stacking and discovery forecasts}
\label{sec:results_population}

A single typical binary neutron star rarely resolves a DM--induced
tidal shift on its own: at the distances of typical 3G detections the
statistical uncertainty is comparable to or larger than the signal,
$\sigma_{\Lambda,i}\gtrsim\Delta\Lambda(M_i)$. The discriminating power of a
catalogue, however, accumulates across events. Here we quantify \emph{how many
BNS detections are required to distinguish a DM-admixed population from a
purely baryonic one at the $3\sigma$ and $5\sigma$ levels}, and how this number
depends on the network, on $f_{\rm DM}$, and on whether $e_0$ is marginalized
over.

\paragraph{Catalogue.}
Component masses are drawn uniformly in $m_{1,2}\in[1.00,1.58]\,M_\odot$, below the smallest maximum mass of all our sequences ($1.62\,M_\odot$, SLy4 at $f_{\rm DM}=0.2$), and
redshifts from the comoving volume weighted by the cosmic star-formation rate of Ref.~\cite{Madau:2014bja}, $p(z)\propto(1+z)^{2.7}[1+((1+z)/2.9)^{5.6}]^{-1}\,dV_c/dz$, out to $z=0.3$ ($D_L\lesssim1.6$\,Gpc; $H_0=67.66\,{\rm km\,s^{-1}\,Mpc^{-1}}$, $\Omega_m=0.315$), and we retain
events with network $\mathrm{SNR}>10$ (all events pass this cut). All three EOS use
the same catalogue, in the same order, and we quote all results for its first
$N=\popnum{Ncommon}$ events. The eccentric catalogue injects
$e_0\in[\popnum{e0lo},\popnum{e0hi}]$ at $f_{\rm ref}=0.05$\,Hz, and its circular
twin has the same masses and distances; since $\sigma_\Lambda$ and the penalty
do not depend on the injected $e_0$ (Sec.~\ref{sec:param_space}), the precise
values matter only for $\sigma_{e_0}$.
Because all catalogue masses lie below the smallest maximum mass, no event is discarded for any EOS or DM fraction, and every result uses the same $N$ events.

\paragraph{Statistic.}
For each event we evaluate $\sigma_{\Lambda,i}$ from the network Fisher matrix
and the shift $\Delta\tilde\Lambda_i$ between the baryonic and DM-admixed
$\tilde\Lambda$ at the same component masses, and form
\begin{equation}
z_i=\frac{\Delta\tilde\Lambda_i}{\sigma_{\Lambda,i}},\qquad
S(N)=\Big(\sum_{i=1}^{N} z_i^{2}\Big)^{1/2}\simeq\sqrt{N\langle z^2\rangle}.
\label{eq:stacking_stat_formal}
\end{equation}
The number of detections needed for a $k\sigma$ separation is the smallest $N$
with $S(N)\geq k$, approximately
\begin{equation}
N_{k\sigma}\simeq\frac{k^{2}}{\langle z^{2}\rangle}.
\label{eq:n_thresholds}
\end{equation}
Because $z_i^2\propto D_L^{-2}$, nearby events weigh most: in our catalogue the
five loudest of 150 events carry $\simeq25\%$ of $\sum_i z_i^2$, and half of it
comes from the loudest $\simeq27$, for every network, so $N_{k\sigma}$ is not set
by a single fortunate event but does vary between catalogue realizations. We estimate this scatter by bootstrap resampling of the events and
quote the median and 68\% interval. Because $z_i^2$ has a heavy tail, the bootstrap interval somewhat understates the scatter between independent catalogues. For BSk22 we ran the full 300-event catalogue: its second half contains the closest event of all ($z=0.021$), which alone carries $\simeq15\%$ of $\sum_i z_i^2$, so that all 300 events give $N_{5\sigma}=4.0$ for ET instead of $4.7$. Over random 150-event subsets of the 300 events, $N_{5\sigma}=4.0$ with a 68\% range of $3.3$--$5.0$; the values for the common $N=150$ in Table~\ref{tab:Nksigma} are therefore representative and, if anything, slightly conservative. The circular and eccentric analyses give
$S_{\rm circ}(N)$ and $S_{\rm ecc}(N)$; the population penalty is
$S_{\rm circ}/S_{\rm ecc}-1$.

\begin{figure*}[t]
  \centering
  \IfFileExists{plots/SN_population.pdf}{\includegraphics[width=\textwidth]{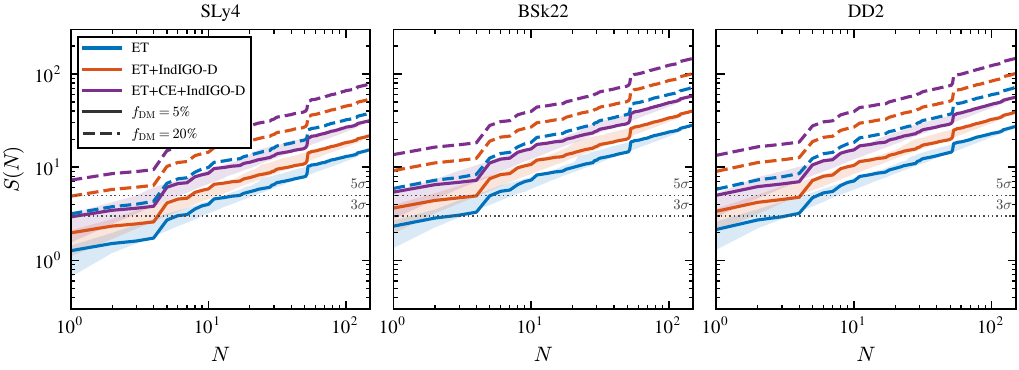}}{\figplaceholder{$S(N)$ for SLy4, BSk22 and DD2 (plots/SN\_population.pdf)}}
  \caption{Cumulative catalogue significance $S(N)=\sqrt{\sum_i z_i^2}$ for
  discriminating a DM-admixed population from a purely baryonic one, versus the
  number of stacked BNS detections $N$ (catalogue order), for SLy4, BSk22 and DD2
  (circular analysis, $\kappa_{\rm ET}=3/2$). Colours denote the network (ET,
  ET$+$IndIGO-D, ET$+$CE$+$IndIGO-D); solid curves: $f_{\rm DM}=0.05$, dashed:
  $f_{\rm DM}=0.20$. Dotted horizontal lines mark $3\sigma$ and $5\sigma$. Shaded
  bands: 68\% spread of $S(N)$ over random orderings of the same events
  ($f_{\rm DM}=0.05$). Component masses lie in
  $[1.00,1.58]\,M_\odot$; $N\le\popnum{Ncommon}$.}
  \label{fig:SN_population}
\end{figure*}

\paragraph{Results.}
Figure~\ref{fig:SN_population} shows $S(N)$ for the three EOS, the three networks and
both DM fractions, and Table~\ref{tab:Nksigma} lists $N_{3\sigma}$ and
$N_{5\sigma}$. For $f_{\rm DM}=0.05$, ET alone needs
$N_{5\sigma}\simeq\popnum{N5-SLy4-ET-05}$ (SLy4), $\popnum{N5-BSk22-ET-05}$ (BSk22) and $\popnum{N5-DD2-ET-05}$ (DD2) detections; the full
ET$+$CE$+$IndIGO-D network needs $\popnum{N5-SLy4-NET-05}$, $\popnum{N5-BSk22-NET-05}$ and $\popnum{N5-DD2-NET-05}$. For $f_{\rm DM}=0.2$
all networks reach $5\sigma$ with at most $\popnum{N5max-20}$ events. SLy4 needs about two to three times
more events than BSk22 and DD2, which need nearly the same number. Since $\sigma_\Lambda$ is EOS-independent,
$N_{k\sigma}\propto\langle\Delta\tilde\Lambda^2\rangle^{-1}$ follows the absolute shifts in Fig.~\ref{fig:lambda_shift}:
they grow from SLy4 to BSk22 with $\Lambda$, but are nearly equal for BSk22 and DD2 over the catalogue
mass range, because the fractional shift of DD2 is smaller. Each added detector roughly halves
$N_{5\sigma}$: IndIGO-D improves $\sigma_\Lambda$ by $\simeq30\%$ at nearly
unchanged SNR, by breaking the degeneracy with the mass and phase parameters,
while CE mainly adds SNR. For BSk22 at $f_{\rm DM}=0.05$,
$\popnum{frac5-BSk22-NET-05}\%$ of the catalogue events individually exceed
$5\sigma$ with the full network (SLy4: $\popnum{frac5-SLy4-NET-05}\%$, DD2: $\popnum{frac5-DD2-NET-05}\%$), against
about $1\%$ for ET alone.

These numbers are small compared with the expected 3G detection rate. The volume
within $z=0.3$ is $\simeq6.4$\,Gpc$^3$ after accounting for cosmological time
dilation, so for local BNS merger rates of
$10$--$1700\,{\rm Gpc^{-3}\,yr^{-1}}$~\cite{LIGOScientific:2021psn} it hosts
$\sim60$--$11\,000$ mergers per year, essentially all above our SNR threshold.
Even the most demanding case in Table~\ref{tab:Nksigma} (SLy4,
$f_{\rm DM}=0.05$, ET alone) thus corresponds to about three months of
observation at the lowest rate and less than a day at the highest.

\paragraph{Population-level eccentricity penalty.}
Marginalizing over $e_0$ raises $N_{k\sigma}$ by the square of the penalty
factor. We find a population penalty of $\popnum{pen-ET}\%$ for ET, $\popnum{pen-ETD}\%$ for
ET$+$IndIGO-D and $\popnum{pen-NET}\%$ for ET$+$CE$+$IndIGO-D, \newtext{the same for all three EOS and both DM fractions} to within $\popnum{penspread}$ percentage points, as expected for a geometric property of the
$\Lambda$--$e_0$ degeneracy [Eq.~\eqref{eq:ecc_penalty}]; the median correlation
$|\rho_{\Lambda e_0}|$ rises from $\popnum{rho-ET}$ (ET) to $\popnum{rho-ETD}$
(ET$+$IndIGO-D) and $\popnum{rho-NET}$ (full network). These are averages
weighted by loudness: with ET alone every event pays $\simeq8\%$, whereas once
IndIGO-D is included the correlation changes sign and the per-event penalty
is $\simeq21\%$ for most events but only $\simeq3\%$ for nearly equal masses ($q\gtrsim0.95$). For $q\to1$ the spin--orbit term, proportional to $\sqrt{1-4\eta}$, makes the phase very sensitive to $\eta$; with the catalogue spins held fixed this pins $\eta$, and fixing $\eta$ removes almost all of the penalty. Excluding these events raises the population penalty to $19\%$ (ET$+$IndIGO-D) and $17\%$ (full network), so the values above, if anything, underestimate the penalty.
The single-event penalties for a $1.4+1.4\,M_\odot$ binary ($\senum{BSk22-00-ET-k15-pen}\%$, $\senum{BSk22-00-ETD-k15-pen}\%$ and $\senum{BSk22-00-NET-k15-pen}\%$; Sec.~\ref{sec:results_ecc}) follow the same network ordering.

\begin{table*}[t]
\centering
\renewcommand{\arraystretch}{1.25}
\setlength{\tabcolsep}{8pt}
\begin{adjustbox}{max width=\textwidth}
\begin{tabular}{llcccc}
\hline\hline
 & & \multicolumn{2}{c}{$f_{\rm DM}=0.05$} & \multicolumn{2}{c}{$f_{\rm DM}=0.20$}\\
\cline{3-4}\cline{5-6}
EOS & Network & $N_{3\sigma}$ & $N_{5\sigma}$ & $N_{3\sigma}$ & $N_{5\sigma}$\\
\hline
\multirow{3}{*}{SLy4}
 & ET                & \popnum{N3-SLy4-ET-05} & \popnum{N5-SLy4-ET-05} & \popnum{N3-SLy4-ET-20} & \popnum{N5-SLy4-ET-20} \\
 & ET$+$IndIGO-D     & \popnum{N3-SLy4-ETD-05} & \popnum{N5-SLy4-ETD-05} & \popnum{N3-SLy4-ETD-20} & \popnum{N5-SLy4-ETD-20} \\
 & ET$+$CE$+$IndIGO-D& \popnum{N3-SLy4-NET-05} & \popnum{N5-SLy4-NET-05} & \popnum{N3-SLy4-NET-20} & \popnum{N5-SLy4-NET-20} \\
\hline
\multirow{3}{*}{BSk22}
 & ET                & \popnum{N3-BSk22-ET-05} & \popnum{N5-BSk22-ET-05} & \popnum{N3-BSk22-ET-20} & \popnum{N5-BSk22-ET-20} \\
 & ET$+$IndIGO-D     & \popnum{N3-BSk22-ETD-05} & \popnum{N5-BSk22-ETD-05} & \popnum{N3-BSk22-ETD-20} & \popnum{N5-BSk22-ETD-20} \\
 & ET$+$CE$+$IndIGO-D& \popnum{N3-BSk22-NET-05} & \popnum{N5-BSk22-NET-05} & \popnum{N3-BSk22-NET-20} & \popnum{N5-BSk22-NET-20} \\
\hline
\multirow{3}{*}{DD2}
 & ET                & \popnum{N3-DD2-ET-05} & \popnum{N5-DD2-ET-05} & \popnum{N3-DD2-ET-20} & \popnum{N5-DD2-ET-20} \\
 & ET$+$IndIGO-D     & \popnum{N3-DD2-ETD-05} & \popnum{N5-DD2-ETD-05} & \popnum{N3-DD2-ETD-20} & \popnum{N5-DD2-ETD-20} \\
 & ET$+$CE$+$IndIGO-D& \popnum{N3-DD2-NET-05} & \popnum{N5-DD2-NET-05} & \popnum{N3-DD2-NET-20} & \popnum{N5-DD2-NET-20} \\
\hline
\end{tabular}
\end{adjustbox}
\caption{Number of stacked BNS detections required for $3\sigma$ and $5\sigma$
discrimination between a DM-admixed and a purely baryonic population (circular
analysis), with 68\% bootstrap intervals, for each EOS, network and DM fraction.
Values are read from $S(N)$ at a common catalogue size $N=\popnum{Ncommon}$
(Fig.~\ref{fig:SN_population}). The eccentric analysis raises each entry by the
square of the population penalty. An entry of 1 means that a single typical detection already reaches the threshold.}
\label{tab:Nksigma}
\end{table*}

\section{Discussion and Systematic Considerations}
\label{sec:discussion}

\paragraph{EOS uncertainty.}
The significance $z_i$ compares two \emph{known} $\Lambda(M)$ relations built on
the same baryonic EOS. In reality the baryonic EOS is uncertain, and a DM core
that lowers $\Lambda$ is largely degenerate with a softer baryonic
EOS~\cite{Koehn:2024mbz,Kunert:2026unified}. Our $S(N)$ and $N_{k\sigma}$
therefore say whether a network can \emph{resolve} the tidal shift produced by a
given DM admixture, not whether it can \emph{attribute} that shift to dark
matter, and are optimistic in this sense. For scale, the difference between SLy4
and BSk22 at $1.4\,M_\odot$, $\Lambda_{\rm BSk22}-\Lambda_{\rm SLy4}\approx330$
(a factor of two), exceeds the DM-induced shift at $f_{\rm DM}=0.05$ and is
comparable to it at $f_{\rm DM}=0.2$ (Fig.~\ref{fig:lambda_shift}). This is
why full Bayesian analyses that infer the baryonic EOS jointly with the DM
parameters find that ET, even combined with CE, is unlikely to establish the
presence of DM in BNS mergers~\cite{Koehn:2024mbz}; our results are the
complementary, known-EOS limit, and quantify the tidal resolving power that such
analyses can at best exploit.
(At $1.4\,M_\odot$ the 5\% shift is $\senum{eos-SLy4-05-dlam}$, $\senum{eos-BSk22-05-dlam}$ and $\senum{eos-DD2-05-dlam}$ for SLy4, BSk22 and DD2, and the 20\% shift $\senum{eos-SLy4-20-dlam}$, $\senum{eos-BSk22-20-dlam}$ and $\senum{eos-DD2-20-dlam}$.) A hierarchical
analysis that marginalizes over EOS and DM parameters, and exploits the
different mass dependence of the two effects, is the natural next step.

\paragraph{Fisher approximation.}
Fisher forecasts are reliable only where the likelihood is close to
Gaussian~\cite{Cutler:1994ys,Vallisneri:2007ev}. For ET alone $e_0$ is poorly
measured ($\sigma_{e_0}/e_0\approx\senum{BSk22-00-ET-k15-rele0}\%$), so ET-only eccentric results are
indicative. Since the phase is linear in $e_0^2$, the Fisher result is exact in $e_0^2$ apart from the
constraint $e_0^2\ge0$, which it ignores; the ground-only penalties are therefore upper estimates.
With IndIGO-D in the network $e_0$ is measured to $\approx\senum{BSk22-00-ETD-k15-rele0}\%$.
We neglect the uncertainty of the source-frame masses inherited from $D_L$
through $z$; since $d\ln\Lambda/d\ln M\approx-6$, this matters for distant events
and would lower $\langle z^2\rangle$.

\paragraph{Waveform systematics.}
Truncating at $f_{\rm high}=1$\,kHz discards late-inspiral tidal information and
is conservative. Conversely, our tidal phase stops at 6PN in $\tilde\Lambda$,
without the $\delta\tilde\Lambda$ contribution, the 6.5PN tail and higher-order
or dynamical tides; at the SNRs of the full network, truncating the tidal series
can bias $\tilde\Lambda$ by $\sim10\%$~\cite{Valletta:2026tidal}. Spins are not
marginalized over, which makes our $\sigma_\Lambda$ optimistic.
The eccentric phase is valid only for $e\ll1$ throughout the band; binaries with
$e(10\,{\rm Hz})\gtrsim10^{-3}$ require waveforms valid at moderate
eccentricity~\cite{Moore:2019xkm}.

\paragraph{Deci-Hz band.}
Integrating IndIGO-D from 0.1\,Hz assumes the whole inspiral from that frequency
is observed, up to $\simeq12$\,yr for the lightest binaries; a 4-yr mission
raises $f_{\rm low}$ to $0.09$--$0.15$\,Hz. For the fiducial binary a 4-yr mission lowers the
penalty from $22.9\%$ to $17.3\%$ (ET$+$IndIGO-D) and from $18.4\%$ to $10.3\%$ (full network; the 7-yr row of Table~\ref{tab:single_tobs} starts at $0.099$\,Hz rather than $0.1$\,Hz, hence $18.4\%$ instead of $18.2\%$), while the
eccentric $\sigma_\Lambda$ changes by less than $4\%$ (Table~\ref{tab:single_tobs}); population
forecasts that marginalize over $e_0$ are thus insensitive to the mission length, whereas circular ones
assume the full in-band inspiral.

\section{Conclusion}
\label{sec:conclusion}

We developed a three-part forecasting framework to assess GW detectability of DM-induced tidal signatures in neutron stars: (i) single-event Fisher constraints on $\Lambda$, (ii) the impact of residual eccentricity on tidal inference, and (iii) population-level discovery forecasts via stacking.
Our approach connects two-fluid DM-admixed stellar structure models to GW measurability through $\Delta\Lambda(M)$ and $\sigma_\Lambda$, and provides a transparent route to estimate the number of detections needed for statistical discrimination between baryonic and DM-admixed populations.
Our main findings are:
(i) for a nearby $1.4+1.4\,M_\odot$ binary, ET alone resolves the DM-induced shift at $f_{\rm DM}=0.2$ with $\Delta\tilde\Lambda/\sigma_\Lambda\approx\senum{BSk22-20-ET-k15-signifecc}$ (BSk22), and $\sigma_\Lambda$ is nearly independent of the EOS;
(ii) treating $e_0$ as a free parameter inflates $\sigma_\Lambda$ by $\senum{BSk22-00-ET-k15-pen}\%$ for ET and $\senum{BSk22-00-ETD-k15-pen}\%$ for ET$+$IndIGO-D with seven years of deci-Hz data, a penalty that is independent of the injected $e_0$, of $f_{\rm DM}$ and of the EOS but grows with the deci-Hz observing time, while the eccentric $\sigma_\Lambda$ does not; with deci-Hz data, residual eccentricities down to $e(10\,{\rm Hz})\sim10^{-7}$ must be modelled;
(iii) for $f_{\rm DM}=0.05$, a $5\sigma$ separation requires $\popnum{N5range-ET}$ detections with ET alone and $\popnum{N5range-NET}$ with ET$+$CE$+$IndIGO-D for our three EOS, i.e.\ well under a year of 3G observations.
All these numbers assume a known baryonic EOS and are upper limits on the ability to attribute a tidal shift to dark matter. A natural extension is to baryonic EOS from the chiral SU(3) quark mean-field model, where a scalar-cut potential stiffens the EOS while the same DM sector softens it~\cite{P:2026pel}, to test how the tidal resolving power depends on the nuclear model.

\begin{acknowledgments}
S.U.N. and H.P. contributed equally to this work.
S.U.N. gratefully acknowledges Poland's high-performance infrastructure PLGrid (HPC Centers: ACK Cyfronet AGH and CI TASK) for providing computer facilities and support within computational grants no.~PLG/2025/018912 and PLG/2026/019469, respectively. D.A.-C. and O.I. acknowledge the support provided by the COST Action FuSe (CA24101).
A.K. sincerely acknowledges the Anusandhan-National Research Foundation (ANRF), Government of India for funding of the research project under the Science and Engineering
Research Board-Core Research Grant (SERB-CRG) scheme
 (File No. CRG/2023/000557).
The work of O.I. has been performed within grant No.~2025/57/B/ST2/03407 of the Polish National Science Center.
\end{acknowledgments}

\appendix

\section{Parameter correlations and full Fisher uncertainties}
\label{app:fisher}

Table~\ref{tab:fisher_circular_eccentric_DM} lists the full circular and eccentric Fisher uncertainties for the fiducial binary, and Table~\ref{tab:single_tobs} their dependence on the IndIGO-D observing time. In IndIGO-D alone the chirp mass and $e_0$ are strongly degenerate [$\rho(\mathcal M_c,e_0)\approx-0.97$], because at low frequency eccentricity mimics a chirp-mass rescaling. Adding ET reduces this only slightly ($\approx-0.91$), and the chirp mass stays correlated with $\Lambda$ [$\rho(\mathcal M_c,\Lambda)\approx-0.65$ in the eccentric analysis]; this chain is what transfers the $e_0$ freedom to $\Lambda$ (Sec.~\ref{sec:results_ecc}).

\IfFileExists{table_single_circ_ecc.tex}{% generated by SingleEvent_figures.ipynb
\begin{table*}[t]\centering\small
\setlength{\tabcolsep}{5pt}
\begin{adjustbox}{max width=\textwidth}
\begin{tabular}{lcccccccc}
\hline\hline
 & \multicolumn{2}{c}{ET} & \multicolumn{2}{c}{CE} & \multicolumn{2}{c}{ET$+$IndIGO-D} & \multicolumn{2}{c}{ET$+$CE$+$IndIGO-D} \\
 & circ & ecc & circ & ecc & circ & ecc & circ & ecc \\
\hline
\multicolumn{9}{l}{\emph{$f_{\rm DM}=0$, $\tilde\Lambda=634$}} \\
$\sigma_{\mathcal M_c}/\mathcal M_c$ ($10^{-6}$\%) & 4.68 & 9.94 & 9.81 & 25.00 & 0.11 & 0.27 & 0.10 & 0.19 \\
$\sigma_\eta/\eta$ ($10^{-3}$\%) & 4.47 & 6.16 & 5.19 & 8.20 & 1.13 & 2.26 & 1.02 & 1.60 \\
$\sigma_\Lambda$ & 7.26 & 7.83 & 6.88 & 7.79 & 5.05 & 6.20 & 3.53 & 4.17 \\
$\sigma_\Lambda/\Lambda$ (\%) & 1.14 & 1.23 & 1.09 & 1.23 & 0.80 & 0.98 & 0.56 & 0.66 \\
penalty (\%) & \multicolumn{2}{c}{7.9} & \multicolumn{2}{c}{13.2} & \multicolumn{2}{c}{22.9} & \multicolumn{2}{c}{18.2} \\
$\rho_{\Lambda e_0}$ & \multicolumn{2}{c}{$-0.38$} & \multicolumn{2}{c}{$-0.47$} & \multicolumn{2}{c}{$+0.58$} & \multicolumn{2}{c}{$+0.53$} \\
$\sigma_{e_0}/e_0$ (\%) & \multicolumn{2}{c}{$286$} & \multicolumn{2}{c}{$2388$} & \multicolumn{2}{c}{$0.0018$} & \multicolumn{2}{c}{$0.0014$} \\
\hline
\multicolumn{9}{l}{\emph{$f_{\rm DM}=0.2$, $\tilde\Lambda=180$}} \\
$\sigma_{\mathcal M_c}/\mathcal M_c$ ($10^{-6}$\%) & 4.68 & 9.94 & 9.81 & 25.00 & 0.11 & 0.27 & 0.10 & 0.19 \\
$\sigma_\eta/\eta$ ($10^{-3}$\%) & 4.47 & 6.16 & 5.19 & 8.20 & 1.13 & 2.26 & 1.02 & 1.60 \\
$\sigma_\Lambda$ & 7.23 & 7.79 & 6.85 & 7.73 & 5.04 & 6.19 & 3.52 & 4.16 \\
$\sigma_\Lambda/\Lambda$ (\%) & 4.01 & 4.32 & 3.80 & 4.29 & 2.80 & 3.44 & 1.96 & 2.31 \\
penalty (\%) & \multicolumn{2}{c}{7.7} & \multicolumn{2}{c}{12.9} & \multicolumn{2}{c}{22.7} & \multicolumn{2}{c}{18.0} \\
$\rho_{\Lambda e_0}$ & \multicolumn{2}{c}{$-0.37$} & \multicolumn{2}{c}{$-0.46$} & \multicolumn{2}{c}{$+0.58$} & \multicolumn{2}{c}{$+0.53$} \\
$\sigma_{e_0}/e_0$ (\%) & \multicolumn{2}{c}{$286$} & \multicolumn{2}{c}{$2388$} & \multicolumn{2}{c}{$0.0018$} & \multicolumn{2}{c}{$0.0014$} \\
\hline
\hline
\end{tabular}
\end{adjustbox}
\caption{Fisher $1\sigma$ uncertainties for a $1.4+1.4\,M_\odot$ BNS at 40\,Mpc (BSk22), circular (5 parameters) versus eccentric (6 parameters, $e_0=0.01$ at $f_{\rm ref}=0.05$\,Hz), $\kappa_{\rm ET}=3/2$; ET and CE up to 1\,kHz, IndIGO-D from 0.1\,Hz ($\approx7$\,yr before merger). Network SNRs: ET 746, CE 1175, ET$+$IndIGO-D 763, ET$+$CE$+$IndIGO-D 1401. The penalty is $\sigma_\Lambda^{\rm ecc}/\sigma_\Lambda^{\rm circ}-1$ and equals $1/\sqrt{1-\rho_{\Lambda e_0}^2}-1$. For ET or CE alone $\sigma_{e_0}>e_0$: the eccentricity is not resolved, and since the phase is linear in $e_0^2$ the ground-only penalties are upper estimates (the Fisher matrix ignores $e_0^2\ge0$).}
\label{tab:fisher_circular_eccentric_DM}
\end{table*}
}{\tbd{missing table\_single\_circ\_ecc.tex}}
\IfFileExists{table_single_tobs.tex}{% generated by SingleEvent_figures.ipynb
\begin{table*}[t]\centering\small
\begin{adjustbox}{max width=\textwidth}
\begin{tabular}{ccccccccccc}
\hline\hline
 & & \multicolumn{3}{c}{ET$+$IndIGO-D} & \multicolumn{3}{c}{CE$+$IndIGO-D} & \multicolumn{3}{c}{ET$+$CE$+$IndIGO-D} \\
$T_{\rm obs}$ (yr) & $f_{\rm low}$ (Hz) & $\sigma_\Lambda^{\rm circ}$ & $\sigma_\Lambda^{\rm ecc}$ & pen.\ (\%) & $\sigma_\Lambda^{\rm circ}$ & $\sigma_\Lambda^{\rm ecc}$ & pen.\ (\%) & $\sigma_\Lambda^{\rm circ}$ & $\sigma_\Lambda^{\rm ecc}$ & pen.\ (\%) \\
\hline
7 & 0.099 & 5.04 & 6.19 & 22.9 & 4.47 & 5.54 & 24.0 & 3.52 & 4.16 & 18.4 \\
5 & 0.112 & 5.26 & 6.35 & 20.6 & 4.70 & 5.66 & 20.3 & 3.71 & 4.21 & 13.7 \\
4 & 0.122 & 5.46 & 6.40 & 17.3 & 4.90 & 5.70 & 16.4 & 3.84 & 4.23 & 10.3 \\
3 & 0.136 & 5.74 & 6.44 & 12.1 & 5.16 & 5.73 & 10.9 & 3.99 & 4.24 & 6.3 \\
2 & 0.159 & 6.11 & 6.46 & 5.7 & 5.48 & 5.74 & 4.8 & 4.14 & 4.24 & 2.5 \\
1 & 0.206 & 6.42 & 6.46 & 0.7 & 5.71 & 5.74 & 0.5 & 4.24 & 4.24 & 0.2 \\
\hline\hline
\end{tabular}
\end{adjustbox}
\caption{Dependence on the IndIGO-D observing time $T_{\rm obs}$, which sets the start frequency $f_{\rm low}$ (leading-order chirp time) for a $1.4+1.4\,M_\odot$ BNS at 40\,Mpc (BSk22, $f_{\rm DM}=0$, $\kappa_{\rm ET}=3/2$, $e_0=10^{-2}$ at 0.05\,Hz). The eccentric $\sigma_\Lambda$ is nearly independent of $T_{\rm obs}$; the penalty grows with $T_{\rm obs}$ because only the circular analysis keeps profiting from the earliest inspiral.}
\label{tab:single_tobs}
\end{table*}
}{\tbd{missing table\_single\_tobs.tex}}

\bibliographystyle{apsrev4-2}
\bibliography{DM_AdmixedNS}

\end{document}